\documentclass[fleqn,10pt]{JLA_article}

\usepackage[english]{babel}
\usepackage{hyperref}
\usepackage{graphicx}
\usepackage{booktabs}
\usepackage{xcolor}
\newcommand{\rev}[1]{\textcolor{black}{#1}}
\newcommand{\revgreen}[1]{\textcolor{black}{#1}}
\newcommand{\revblue}[1]{\textcolor{black}{#1}}
\AtEveryBibitem{%
  \iffieldequalstr{entrykey}{Feng2025aied}{\color{black}}{%
    \iffieldequalstr{entrykey}{khosravi2022explainable}{\color{black}}{}}%
}

\hypersetup{
    hidelinks,
    colorlinks,
    breaklinks=true,
    urlcolor=color2,
    citecolor=color1,
    linkcolor=color1,
    bookmarksopen=false,
    pdftitle={Is Generative AI Reshaping Research Topics? Evidence from Fifteen Years of Learning Analytics},
    pdfauthor={Anirudh Harish, Conrad Borchers}
}

\PaperTitle{Is Generative AI Reshaping Research Topics? Evidence from Fifteen Years of Learning Analytics}

\Authors{\rev{Anirudh Harish\textsuperscript{1}, Conrad Borchers\textsuperscript{2}}}
\affiliation{\rev{\textsuperscript{1}\textit{Corresponding author. Email: \nolinkurl{anirudhharish672@gmail.com}. University of North Texas, Denton, Texas, USA. ORCID iD: \nolinkurl{https://orcid.org/0009-0008-6274-460X}.}}}
\affiliation{\rev{\textsuperscript{2}\textit{Email: \nolinkurl{c.borchers@vanderbilt.edu}. Vanderbilt University, Nashville, Tennessee, USA. ORCID iD: \nolinkurl{https://orcid.org/0000-0003-3437-8979}.}}}


\Submitted{}
\Accepted{}
\Published{}

\Volume{}
\Number{}
\Pages{}
\Doi{}

\Notesname{Notes for Practice}

\note{AI has long supported learning analytics through prediction, automated assessment, and feedback, while recent generative AI systems have expanded the technologies available to researchers and practitioners.}

\note{We find that generative AI is concentrated primarily within established learning analytics research trajectories, especially Automated Feedback. \rev{\revgreen{A GenAI-intensive subgroup was identified within this region.}}}

\note{Researchers and practitioners should distinguish the adoption of new AI technologies from broader changes in pre-existing learning analytics topics as established educational problems may persist even as the technologies used to address them change substantially.}

\Abstract{\revblue{Artificial intelligence (AI) has long contributed to learning analytics through prediction, automated assessment, and adaptive systems. We examine whether generative AI (GenAI) is creating new research topics or transforming established ones in 936 Learning Analytics and Knowledge conference papers from 2011--2025. Across 935 papers, AI mentions increased from 0.61 per 10,000 words in 2011 to 20.35 in 2025. Using 934 abstracts, we align six clusters derived from MiniLM embeddings with previously identified topical centers. All six topical centers exhibited greater semantic change between 2011--2021 and 2024--2025 than expected under historical within-topic resampling. Social Learning and Automated Feedback exhibited the largest shifts, although no recent titles or abstracts in Social Learning explicitly referenced GenAI. Automated Feedback accounted for 36 of 49 recent papers referencing GenAI (73.5\%). The seven-cluster solution identified a GenAI-intensive subgroup on essay scoring and feedback within a longstanding research trajectory on automated writing evaluation. GenAI references are unevenly distributed across learning analytics subareas, partially mirroring previously documented trends in their relative prevalence. These findings suggest that emerging technologies can amplify existing trends in research attention without necessarily giving rise to distinct new research directions.}}

\begin{document}

\flushbottom

\maketitle

\thispagestyle{fancy}

\section{Introduction}

Artificial intelligence (AI) has long intersected with learning analytics through predictive modeling, automated assessment, adaptive systems, and methods for extracting patterns from learner data \autocite{siemens2012learning,swiecki2022assessment}. The recent emergence of generative AI (GenAI) and large language models (LLMs), however, raises a different question from whether AI has simply become more prevalent in learning analytics research. Recent commentary has discussed how LLMs could support educational content generation, interaction, personalization, assessment, and other learning activities \autocite{kasneci2023chatgpt}, but these proposed applications do not by themselves reveal how GenAI is changing the intellectual organization of learning analytics research.

GenAI could be producing a distinct new research trajectory with its own problems and methods, or it could be changing how researchers approach longstanding learning analytics problems such as prediction, assessment, and feedback \autocite{siemens2012learning,banihashem2022feedback,swiecki2022assessment}. Distinguishing these possibilities matters because they imply different forms of scientific development within the field. A distinct topical trajectory would suggest that GenAI is expanding the set of research problems and questions that learning analytics treats as central, whereas transformation within established trajectories would indicate substantial methodological change without an equivalent reorganization of the field's intellectual structure. This distinction therefore affects how the learning analytics community interprets emerging research priorities and evaluates whether GenAI is opening genuinely new lines of inquiry or primarily changing the tools used to address longstanding educational problems.

The Learning Analytics and Knowledge (LAK) conference provides a consistent longitudinal setting for this analysis. We build on the curated 2011--2025 LAK corpus and the six persistent topical centers identified by \textcite{Svabensky2026fifteen}: SRL \& Study Strategies, Dashboards \& Theory, Social Learning, Automated Feedback, Multimodal Analytics, and Outcome Prediction. That study tracked the representation of these clusters across successive time periods, providing an empirical baseline against which we examine recent AI-related change. Our findings therefore characterize the LAK research community specifically, while extension to the Journal of Learning Analytics and adjacent venues remains important future work.

We extend this prior analysis by examining how AI prevalence and topical organization changed across the fifteen-year LAK corpus. RQ1 measures explicit AI discourse over time, while RQ2 tests whether recent GenAI activity forms a distinct topical center or is concentrated within established LAK research trajectories. Together, these analyses distinguish growth in the visibility of a technology from change in the field's underlying topical structure.
We investigate two research questions:

\begin{description}
    \item[RQ1:] How has the prevalence of AI-related discourse in the LAK conference corpus changed from 2011 to 2025?
    \item[RQ2:] Does recent generative AI research form a distinct topical center within LAK, or is it primarily incorporated into established research trajectories?

\end{description}

To operationalize RQ1, we measure explicit AI discourse using both normalized mention density and the annual percentage of papers containing ``AI'' or ``artificial intelligence.'' For RQ2, we distinguish \emph{topic emergence}, in which recent GenAI research forms a semantically distinct cluster, from \emph{topic transformation}, in which GenAI becomes concentrated within an established topical region while retaining continuity with earlier work. Combining longitudinal prevalence, semantic change, and clustering robustness therefore allows us to distinguish technological adoption from broader topical reorganization in LAK.

\section{Related Work}

AI and learning analytics have developed alongside one another for decades. \textcite{doroudi2023histories} shows that early AI research was closely connected to cognitive science and theories of human learning, while learning analytics emerged alongside neighboring data-intensive communities such as educational data mining \autocite{ferguson2012learning,siemens2012learning}. Quantitative reviews have documented substantial methodological and topical diversity in the field \autocite{papamitsiou2014learning,viberg2018current}. Most recently, \textcite{Svabensky2026fifteen} identified six persistent topical centers across 936 LAK papers: SRL \& Study Strategies, Dashboards \& Theory, Social Learning, Automated Feedback, Multimodal Analytics, and Outcome Prediction. These centers provide the longitudinal baseline for our analysis.

AI has been particularly relevant to assessment and feedback. Prior work has examined how learning analytics supports feedback practices, how AI changes assessment, and how educational AI raises questions of explainability and human-centered design \autocite{banihashem2022feedback,swiecki2022assessment,khosravi2022explainable}. Generative AI and large language models add capabilities for generating and transforming natural-language content, interactive dialogue, personalization, and assessment \autocite{kasneci2023chatgpt}. However, increasing use of a technology does not necessarily imply the emergence of a new research topic. Because learning analytics develops through overlapping methodological and disciplinary paradigms \autocite{baker2021paradigms}, GenAI may instead be incorporated into established research trajectories.

Existing work therefore documents LAK's persistent topical structure and the growing role of AI in education, but does not establish whether the recent GenAI wave constitutes a distinct topical center within LAK. We address this gap by examining where GenAI activity appears relative to the established LAK topic structure and whether alternative clustering solutions isolate a distinct GenAI-oriented region.

\section{Methods}

Our analysis combines longitudinal full-text measurement with abstract-based semantic analysis. We first define the analytic corpus and measure explicit AI discourse over time for RQ1, then use sentence embeddings and clustering to examine topical structure, temporal semantic change, and AI/GenAI concentration for RQ2, followed by robustness analyses under alternative cluster solutions.

\subsection{Corpus}

We analyzed the LAK conference corpus spanning 2011--2025, consisting of 936 full and short papers and associated metadata \autocite{Svabensky2026fifteen}. For LAK 2011--2019, the fifteen-year corpus builds on the public LAK Conference Dataset assembled by Xavier Ochoa, which contains bibliographic information for papers published across the first nine LAK conferences \autocite{ochoa2019dataset}.
Full-text files were available for 935 of the 936 papers and were used for RQ1. One paper, ``Topic Development to Support Revision Feedback'' \rev{(Vytasek et al. in LAK19)}, was excluded because no corresponding extracted text file was available in the corpus. For RQ2, 934 papers contained usable abstracts and were included in the semantic clustering analysis. Two papers were excluded because their corpus metadata contained no abstract text: ``Identifying Gaze Behavior Evolution via Temporal Fully-Weighted Scanpath Graphs'' \rev{(Davalos et al. in LAK23)} and ``Student Effort and Progress Learning Analytics Data Inform Teachers' SEL Discussions in Math Class'' \rev{(Brezack et al. in LAK24)}. \rev{The exclusions reflect missing extracted text and abstracts in the files used for analysis.}

\subsection{RQ1: AI Prevalence Over Time}

To quantify explicit AI discourse over time, we analyzed the extracted full text of 935 LAK papers. Documents were lowercased and tokenized using word boundaries. We counted the standalone abbreviation ``AI'' and the exact phrase ``artificial intelligence,'' then aggregated mentions and total words by publication year.

Because publication volume and paper length varied across years, we normalized AI counts as mentions per 10,000 words, which we refer to as \textit{AI density}.
We also calculated the number and percentage of papers in each year containing at least one explicit AI mention (across any section of the manuscript), providing a paper-level measure of how broadly AI terminology was distributed across the corpus.

\subsection{RQ2: Semantic Representation and Topic Clustering}

To examine whether AI altered the topical organization of LAK research, we closely followed the semantic representation approach used in the prior fifteen-year analysis \autocite{Svabensky2026fifteen}. We encoded each usable abstract with the SentenceTransformer
\texttt{all-MiniLM-L6-v2} model. Sentence embeddings convert each abstract into a fixed-length numerical vector intended to represent its semantic content. Abstracts discussing similar concepts are therefore expected to have vectors that are closer together in the embedding space, even when they do not use exactly the same words. This representation allows papers to be compared and clustered based on semantic similarity rather than simple keyword overlap \autocite{reimers2019sentencebert}.
Embeddings were L2-normalized to unit length before clustering. This normalization gives each embedding vector a Euclidean norm of 1, so subsequent cosine-based comparisons depend on vector direction rather than vector magnitude.

We applied k-means clustering using scikit-learn \autocite{pedregosa2011scikit} and calculated cosine-based silhouette scores for candidate solutions from $k=2$ through $k=10$. All k-means fits used a fixed random seed of 42 and 20 centroid initializations to make the clustering procedure reproducible. \rev{The silhouette score compares cohesion within a cluster with separation from the nearest alternative cluster. Scores near zero indicate overlap between clusters.} The $k=7$ solution produced the highest observed silhouette score (0.0860), while the score for $k=6$ was similar (0.0829). We retained $k=6$ as the primary comparison solution because the prior fifteen-year LAK analysis identified six broad topical centers \autocite{Svabensky2026fifteen}. Our goal was therefore not to claim an exact computational replication of the earlier clustering solution, but to construct a six-cluster semantic representation that could subsequently be compared with the six previously reported topical centers.

For interpretation, we ranked papers within each cluster by cosine similarity to the cluster centroid and selected the five nearest papers as representative examples. One author manually reviewed the titles and abstracts of these representative papers and compared their substantive focus with the descriptions and representative examples of the six topical centers reported by \textcite{Svabensky2026fifteen}. Each cluster was then assigned the published topical label that most closely matched its representative papers, producing a one-to-one post-hoc alignment with SRL \& Study Strategies, Dashboards \& Theory, Social Learning, Automated Feedback, Multimodal Analytics, and Outcome Prediction. Because this alignment was based on manual interpretation by one author rather than an independent multi-coder validation, we treat these labels as approximate aligned topical centers rather than exact reproductions of the original clusters.

\subsection{Temporal Semantic Change}

We divided the corpus into three periods: 2011--2021 as a historical baseline, 2022--2023 as a transition period surrounding the emergence of contemporary GenAI, and 2024--2025 as the most recent period. \rev{The baseline precedes the public release of ChatGPT in November 2022, which falls within the transition period. The 2024--2025 period begins with LAK24, which hosted the first Generative AI for Learning Analytics (GenAI-LA) workshop.\footnote{See the LAK24 pre-conference program: \url{https://www.solaresearch.org/events/lak/lak24/pre-conference-schedule/}.}} 

Within each aligned topical center, we calculated separate embedding centroids for each period and defined semantic shift as \rev{one minus cosine similarity}. Larger values indicate greater semantic difference between period centroids. We focus on the 2011--2021 versus 2024--2025 comparison as the clearest historical-to-recent contrast. To examine whether semantic change was associated with growing AI activity, we correlated each cluster's change in broad-AI prevalence with its semantic shift using Pearson and Spearman correlations. Because these analyses contain only six aligned topical clusters, we interpret the correlations as exploratory rather than confirmatory.

\rev{To benchmark the historical-to-recent centroid distances against variation within the baseline period, we sampled baseline abstracts with replacement within each of the six aligned clusters. Each of 10,000 resamples per cluster contained the same number of embeddings as its 2024--2025 subset. For each resample, we computed the cosine distance between its mean embedding and the centroid of all 2011--2021 embeddings in that cluster. We calculated upper-tail Monte Carlo $p$-values as $(b+1)/(10{,}000+1)$, where $b$ counts resampled distances at least as large as the observed distance. We adjusted the six $p$-values using Holm's method. The benchmark conditions on the fitted clusters and empirical baseline distribution.}

\subsection{AI and GenAI Identification Within Topic Centers}

For RQ2, we identified AI-related terminology in paper titles and abstracts, which provide a standardized summary of each paper's primary focus and align with the abstract-based semantic representation used for clustering. Because RQ1 and RQ2 measure different constructs, they use different operationalizations: RQ1 captures explicit AI discourse using only ``AI'' and ``artificial intelligence,'' whereas RQ2 uses a broader vocabulary to identify AI-related activity within topical regions.

Broad AI terminology included ``AI,'' ``artificial intelligence,'' ``machine learning,'' ``deep learning,'' ``neural network'' or ``neural networks,'' ``natural language processing,'' and ``NLP,'' together with the GenAI terms described below. GenAI terminology included ``generative AI,'' ``GenAI,'' ``large language model'' or ``large language models,'' ``LLM'' or ``LLMs,'' ``GPT,'' and ``ChatGPT.'' We also checked ``generative artificial intelligence'' and named systems or model families including Claude, Gemini, Llama, and Midjourney; these added no newly classified papers.

For each aligned topical center and period, we calculated the percentage of papers whose title or abstract contained broad-AI terminology and the percentage containing GenAI terminology. Using titles and abstracts reduces the influence of incidental mentions elsewhere in the paper and keeps the terminology analysis aligned with the text used to define topical structure.

\subsection{Clustering Robustness Analysis}

To test whether the RQ2 interpretation depended on selecting $k=6$, we reclustered the same normalized embeddings using $k=5$ and $k=7$. Their silhouette scores were 0.0793 and 0.0860, respectively, compared with 0.0829 for $k=6$. For each alternative solution, we compared paper assignments with the primary $k=6$ clusters, inspected centroid-nearest representative papers, and recalculated broad-AI and GenAI prevalence across the same three periods. We interpreted persistent GenAI concentration within clusters primarily associated with an established topical region as evidence consistent with topic transformation, whereas a distinct GenAI-intensive cluster not primarily associated with one established region would provide stronger evidence of topic emergence.

\subsection{Reproducibility}

\revgreen{The analysis builds on the open LAK corpus released by \textcite{Svabensky2026fifteen}. All analysis code and environment specifications are maintained in a public repository at} \url{https://github.com/lapslab/genai-topic-change-lak27}. The repository also identifies the upstream data sources used in this study and provides instructions for obtaining the source materials needed to reproduce the analyses. \rev{OpenAI ChatGPT assisted with manuscript revision, the development of the bootstrap analysis script, and the preparation of Figure 1.}

\section{Results}

\subsection{RQ1: Growth of AI Discourse in LAK Research}

Across 935 papers comprising 6,937,091 extracted words, we identified 4,006 explicit mentions of ``AI'' or ``artificial intelligence.'' Overall, 475 papers (50.8\%) contained at least one explicit AI mention. AI density remained comparatively low during the early years of LAK. It was 0.61 mentions per 10,000 words in 2011 and remained below 1.0 through 2018. Density subsequently increased to 1.76 in 2019 and 3.11 in 2021. In 2011, 6 of 24 papers (25.0\%) contained at least one explicit AI mention.

\begin{figure}[t]
    \centering
    \includegraphics[width=.8\linewidth]{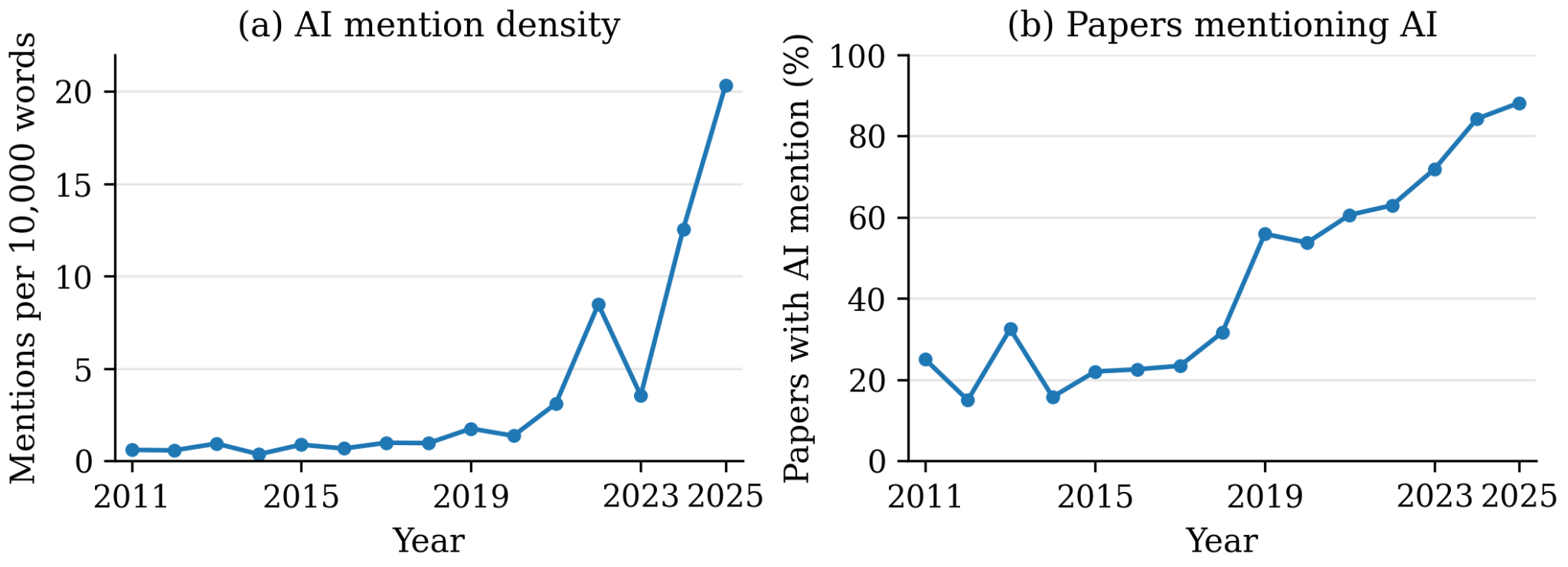}
    \caption{AI discourse in LAK, 2011--2025.}
    \label{fig:ai-growth}
\end{figure}

A sharper increase emerged thereafter. AI density reached 8.49 mentions per 10,000 words in 2022 before decreasing to 3.55 in 2023. It then increased substantially to 12.55 in 2024 and reached a corpus-wide maximum of 20.35 in 2025. By 2025, 89 of 101 papers (88.1\%) contained at least one explicit AI mention.
Thus, AI density in 2025 was approximately 33.4 times its 2011 level. Raw mentions similarly increased from 8 mentions in 2011 to 1,751 in 2025. Because these estimates are normalized by yearly word volume, the increase cannot be explained solely by changes in the number or length of LAK publications.
Both measures show a strong rise in explicit AI discourse over time (Figure~\ref{fig:ai-growth}). Although normalized mention density decreased from 8.49 in 2022 to 3.55 in 2023, the percentage of papers containing at least one explicit AI mention increased from 62.9\% to 71.8\% over the same interval. By 2024--2025, both mention density and paper-level prevalence had reached their highest levels in the corpus.

\subsection{RQ2: AI Prevalence Within Aligned Topic Centers}
We first examined whether recent AI and GenAI activity was concentrated within the aligned topical regions before evaluating whether alternative clustering solutions produced evidence of a distinct GenAI-oriented topic.
AI prevalence increased within several established LAK topical centers, but the increase was highly uneven.
The cluster aligned with Automated Feedback showed the strongest concentration of recent AI and GenAI activity. Broad-AI prevalence increased from 25.0\% in 2011--2021 to 94.1\% in 2024--2025; in the recent period, 48 of 51 papers referenced broad AI terminology and 36 of 51 referenced GenAI or LLM terminology. Outcome Prediction was also comparatively AI-intensive, with 21 of 38 recent papers referencing broad AI terminology and 6 of 38 referencing GenAI.

Recent AI activity was more limited in the remaining aligned clusters. Broad-AI terminology appeared in 9 of 21 Multimodal Analytics papers, 6 of 26 Dashboards \& Theory papers, 7 of 45 SRL \& Study Strategies papers, and 5 of 14 Social Learning papers in 2024--2025. GenAI terminology appeared in only 3, 3, 1, and 0 papers in those clusters, respectively. Table~\ref{tab:rq2summary} reports the full period-specific percentages.

\subsection{RQ2: AI Growth and Semantic Shift Across Topic Centers}

We next examined whether clusters experiencing larger increases in broad-AI prevalence also showed greater semantic change. Across the six aligned topical clusters, the increase in broad-AI prevalence from 2011--2021 to 2024--2025 was positively associated with semantic shift. The Spearman rank correlation was $\rho=0.83$ ($p=.042$), while the Pearson correlation was $r=0.72$ ($p=.103$). Given the six cluster-level observations, these statistics are interpreted as exploratory rather than confirmatory. The pattern was not reproduced when considering recent GenAI prevalence alone: 2024--2025 GenAI prevalence had little rank association with semantic shift ($\rho=0.03$, $p=.957$). This contrast suggests that semantic movement across LAK topic regions is more closely aligned with the broader increase in AI-related activity than with GenAI terminology alone.

The cluster aligned with Social Learning exhibited the largest semantic shift between the historical and recent periods (0.1313) despite having 0\% GenAI prevalence in 2024--2025. The cluster aligned with Automated Feedback exhibited a similarly large semantic shift (0.1238), but unlike the Social Learning-aligned cluster, \revgreen{this change coincided with a high prevalence of GenAI references.}
Other aligned topical clusters showed more moderate semantic movement. The Multimodal Analytics-aligned cluster had a semantic shift of 0.0693, the Outcome Prediction-aligned cluster 0.0692, and the SRL \& Study Strategies-aligned cluster 0.0438. The Dashboards \& Theory-aligned cluster was the most semantically stable in this comparison, with a shift of 0.0324.

The contrast between the Social Learning- and Automated Feedback-aligned clusters is particularly informative: both experienced substantial semantic movement, but only the Automated Feedback-aligned cluster simultaneously became dominated by GenAI-related research.
\rev{All six observed distances exceeded the 95th percentile of their baseline-resampling distributions. No resampled distance reached the observed distance in five clusters; ten of 10,000 did so in Dashboards \& Theory. The Holm-adjusted upper-tail $p$-values were .0006 for five clusters and .0011 for Dashboards \& Theory. Social Learning had the largest absolute distance (0.1313), while Automated Feedback had the largest distance relative to its reference mean (0.1238 versus 0.0124).}

\subsection{Clustering Robustness Across Alternative Solutions}

\rev{The alternative clustering solutions showed different degrees of GenAI concentration within feedback-oriented regions.} Under $k=5$, the most GenAI-intensive cluster contained 63 papers from 2024--2025, of which 38 (60.3\%) explicitly referenced GenAI terminology. The cluster contained 194 papers overall, and 106 (54.6\%) came from the $k=6$ cluster aligned with Automated Feedback.
Under $k=7$, the most GenAI-intensive cluster contained 27 papers from 2024--2025, of which 20 (74.1\%) explicitly referenced GenAI terminology. Across all years, 83 of its 85 papers (97.6\%) came from the $k=6$ cluster aligned with Automated Feedback. Its centroid-nearest representative papers included work on automated writing evaluation and essay feedback from 2015, 2016, and 2021 alongside recent 2025 work involving LLM-based and human-AI essay scoring.
\rev{\revgreen{The $k=7$ solution identifies a GenAI-intensive subgroup, that is, recent LLM-based essay scoring clusters with earlier work on automated writing evaluation and feedback.}}

The $k=7$ solution largely subdivided the primary $k=6$ structure rather than introducing a new cross-cutting GenAI region. Five $k=7$ clusters were strongly dominated by a single aligned $k=6$ topic: Social Learning (96.1\%), SRL \& Study Strategies (94.3\%), Dashboards \& Theory (92.0\%), Multimodal Analytics (88.6\%), and Automated Feedback (97.6\%). The remaining two $k=7$ clusters were both most strongly associated with Outcome Prediction, with dominant-source proportions of 82.0\% and 63.5\%.
Table \ref{tab:rq2summary} summarizes AI prevalence, GenAI prevalence, semantic shift, and the $k=7$ alignment of the six primary $k=6$ topical clusters.

\begin{table}[hbt]
\caption{AI prevalence and semantic shift across the six primary $k=6$ aligned topic centers, with the corresponding composition observed under the $k=7$ solution.}
\centering
\begin{tabular}{lrrrrrl}
\toprule
Aligned $k=6$ topic &
\multicolumn{1}{c}{AI 11--21} &
\multicolumn{1}{c}{AI 22--23} &
\multicolumn{1}{c}{AI 24--25} &
\multicolumn{1}{c}{GenAI 24--25} &
\multicolumn{1}{c}{Shift} &
$k=7$ alignment \\
\midrule
SRL \& Study Strategies & 0.0\% & 0.0\% & 15.6\% & 2.2\% & 0.0438 & SRL: 94.3\% \\
Dashboards \& Theory & 2.1\% & 4.0\% & 23.1\% & 11.5\% & 0.0324 & Dashboards: 92.0\% \\
Social Learning & 3.9\% & 25.0\% & 35.7\% & 0.0\% & 0.1313 & Social: 96.1\% \\
Automated Feedback & 25.0\% & 55.6\% & 94.1\% & 70.6\% & 0.1238 & Feedback: 97.6\% \\
Multimodal Analytics & 14.1\% & 11.5\% & 42.9\% & 14.3\% & 0.0693 & Multimodal: 88.6\% \\
Outcome Prediction & 24.3\% & 56.5\% & 55.3\% & 15.8\% & 0.0692 & Outcome: 82.0/63.5\% \\

\bottomrule
\end{tabular}
\label{tab:rq2summary}
\end{table}

\section{Discussion}

Prior quantitative mappings have characterized the intellectual structure of learning analytics and adjacent educational AI research \autocite{dawson2014current,Feng2025aied,Svabensky2026fifteen}. \rev{\textcite{dawson2014current} mapped the development of LA through publications and citation networks. In the broader AI in Education literature, \textcite{Feng2025aied} identified feedback and assessment among the research interests associated with GenAI. Our LAK-specific results locate this development within a topical region that also contains earlier automated writing evaluation research.} Our study extends this work by asking whether the recent rise of GenAI within LAK represents a semantically distinct topical region or technological change within established research trajectories. Across the tested clustering solutions, GenAI remained concentrated most strongly in the region aligned with Automated Feedback rather than forming a clearly independent field-wide topic.

The concentration of recent GenAI work in the cluster aligned with Automated Feedback is consistent with a longer-standing connection between learning analytics, feedback, and assessment. \textcite{banihashem2022feedback} showed that learning analytics has already been used to support feedback practices through the combination of educational data, analytic methods, and feedback interventions. Likewise, \textcite{swiecki2022assessment} described AI as creating new possibilities for assessment while also introducing new challenges, and \textcite{khosravi2022explainable} emphasized that educational AI raises questions of explainability, transparency, and human-centered design. Our findings place recent GenAI work within this existing trajectory: LLM-based feedback and evaluation appear less like an unrelated new topic and more like a technological extension of longstanding work on automated assessment and feedback.
This distinction matters because technological novelty does not necessarily imply topical novelty. The representative papers occupying the same semantic region include pre-GenAI work on automated writing evaluation and feedback, suggesting continuity in the underlying educational problem even as the computational tools have changed substantially. In this sense, GenAI appears to be altering how an established learning analytics problem is addressed rather than replacing the problem itself.

The clustering robustness analyses further qualify this interpretation. Across both $k=5$ and $k=7$, recent GenAI activity remained concentrated in feedback-oriented semantic regions rather than separating cleanly into an independent field-wide topic. \rev{Under $k=7$, the most GenAI-intensive cluster drew 83 of its 85 papers from the Automated Feedback-aligned cluster at $k=6$, suggesting specialization within that area of research. The Outcome Prediction-aligned region also split into two clusters.} The $k=5$ solution similarly retained a feedback-centered concentration of GenAI work. Taken together, these alternative clustering solutions suggest that our interpretation is not an artifact of choosing exactly six clusters, while still leaving open the possibility that different representations, corpora, or future years could reveal a more distinct GenAI topic.

\revgreen{At the same time, GenAI references alone do not account for semantic change across LAK. Our exploratory cluster-level analysis suggests that topical regions with larger increases in broad-AI references also tended to exhibit greater semantic movement. Social Learning exhibited the largest absolute semantic shift despite the absence of recent GenAI references.} \rev{The baseline-resampling results indicate that this movement exceeds the variation expected from drawing equally sized samples from the historical abstracts in each fitted cluster.} \revgreen{In contrast, \textcite{Svabensky2026fifteen} identified Social Learning as one of the most semantically stable topical centers across five-year periods. Differences in temporal windows and clustering solutions may account for this discrepancy. The substantial shifts in Social Learning also caution against attributing topical evolution to GenAI alone.} This is consistent with the view that learning analytics develops through interacting methodological and conceptual paradigms rather than through a single technological trajectory \autocite{baker2021paradigms}.

Taken together, these findings contribute a way to distinguish technological adoption from topical reorganization in learning analytics. Prior work has documented the field's historical development, its persistent topical structure, and the growing role of AI in assessment and feedback, but these perspectives do not by themselves show whether a major new technology creates a distinct research trajectory or becomes incorporated into existing ones. By combining longitudinal AI prevalence with semantic clustering and robustness analyses, this study shows that recent GenAI activity in LAK is currently more consistent with transformation within established topical regions than with the emergence of a clearly independent field-wide topic. This distinction matters for how the field interprets technological change: rapid uptake of a new tool should not automatically be treated as evidence that the underlying intellectual structure of learning analytics has been replaced.

Future work should test whether this pattern persists as the literature grows and whether it generalizes beyond LAK to the Journal of Learning Analytics and adjacent venues. Alternative semantic representations, dynamic topic models, and citation or collaboration networks could further identify when technological adoption begins to produce genuinely new topical structure.

\section{Limitations}

Three limitations are most important for interpreting these findings. Our measures of AI activity depend on explicit terminology: the narrow full-text measure used for RQ1 can miss AI-related work that does not use the labels ``AI'' or ``artificial intelligence,'' while the broader title-and-abstract vocabulary used for RQ2 may still omit relevant papers or capture terminology that is not central to a study. The semantic analyses are exploratory because the cluster labels were aligned post hoc by one author, silhouette scores indicate substantial overlap among clusters, and the association between changes in AI prevalence and semantic shift is based on only six aligned topic centers and cannot establish that AI caused the observed semantic change. \rev{Abstract embeddings may omit relevant aspects of the full papers. The bootstrap holds the fitted cluster assignments and full empirical baseline centroid fixed. It does not quantify uncertainty in the baseline centroid or clustering solution, and the resampling distributions are not confidence intervals for the observed temporal shifts.} Finally, the study examines only the LAK conference, so the patterns reported here may not generalize to journals, neighboring educational technology venues, or the broader learning analytics community.

\section{Conclusion}

The rapid adoption of GenAI raises questions about whether technological advances are changing the educational problems learning analytics researchers investigate or primarily the methods they use to address them. We examined this question through a longitudinal analysis of AI discourse, topical structure, and semantic change across fifteen years of LAK publications.
\rev{The results show substantial growth in AI-related discourse, but the tested clustering solutions provide stronger evidence of change within established topical regions than of a clearly independent GenAI topic. Recent GenAI work was especially concentrated in the cluster aligned with Automated Feedback, and this feedback-centered concentration persisted across all tested clustering solutions. The baseline-resampling analysis also indicates that all six aligned topical centers moved more than expected from within-baseline variation under the fitted clustering solution. \revgreen{Social Learning and Automated Feedback exhibited the largest semantic shifts despite markedly different levels of GenAI prevalence. Prior research on the same LAK corpus documented growth in Automated Feedback and declining representation of Social Learning. Hence, our findings suggest that the distribution of GenAI research partly coincides with these shifts in research attention, while substantial semantic change also occurs in areas with few or no explicit GenAI references.}}

The main contribution of this study is to distinguish technological adoption from the emergence of new research directions in learning analytics. \revgreen{Recent GenAI research is concentrated within established research areas, particularly Automated Feedback, which has gained prominence within LAK. At the same time, considerable semantic change has occurred in areas with few or no explicit GenAI references.} These findings highlight the limitations of technological adoption as an indicator of scientific progress. The longer-term significance of GenAI for learning analytics will depend on whether it advances our understanding of longstanding educational problems, enables the investigation of previously intractable questions, and gives rise to fundamentally new research questions and directions.

\phantomsection

\printbibliography

\end{document}